\documentclass[twocolumn,superscriptaddress,longbibliography,amsmath,amssymb]{revtex4-2}
\usepackage{graphicx} 
\usepackage{dcolumn} 
\usepackage{bm} 
\usepackage{xcolor}
\usepackage{float}
\usepackage{hyperref}
\usepackage{xcolor}
\usepackage[normalem]{ulem}

\newcommand{\pr}{\partial}
\renewcommand{\r}{\boldsymbol{r}}
\newcommand{\Ub}{\boldsymbol{U}}
\newcommand{\ut}{\tilde{u}}
\newcommand{\kb}{\boldsymbol{k}}

\newcommand{\Et}{\tilde{E}}
\newcommand{\Nt}{\tilde{N}}
\newcommand{\Ht}{\tilde{H}}

\begin{document}

    \title{Alteration of Nonlinear Cascade Topology of Turbulence in Shear Flows: the Two-Dimensional Case}

    \author{L. Burdiladze}
    \email{l.burdiladze@hzdr.de}
    \affiliation{Helmholtz-Zentrum Dresden-Rossendorf, Bautzner Landstr. 400, 01328 Dresden, Germany}
    \affiliation{Department of Physics, Faculty of Exact and Natural Sciences, Tbilisi State University, 0179 Tbilisi, Georgia}
    \affiliation{E.  Kharadze Georgian National Astrophysical Observatory, 0301 Abastumani, Georgia}
    
    \author{G.  Mamatsashvili}
    \affiliation{Helmholtz-Zentrum Dresden-Rossendorf, Bautzner Landstr.  400, 01328 Dresden, Germany}
    \affiliation{E.  Kharadze Georgian National Astrophysical Observatory, 0301 Abastumani, Georgia}
    
    \author{G. Chagelishvili}
    \affiliation{E.  Kharadze Georgian National Astrophysical Observatory, 0301 Abastumani, Georgia}
    \affiliation{M. Nodia Institute of Geophysics, Tbilisi State University, 0179 Tbilisi, Georgia}

    \author{R. Chanishvili}
    \affiliation{E.  Kharadze Georgian National Astrophysical Observatory, 0301 Abastumani, Georgia}
    
    \author{F. Stefani}
    \affiliation{Helmholtz-Zentrum Dresden-Rossendorf, Bautzner Landstr. 400, 01328 Dresden, Germany}
    
    \date{\today}

    \begin{abstract}
       Turbulent cascades are conventionally understood mainly as radial transfers of energy across scales in Fourier space. We demonstrate that in shear flows the topology of nonlinear transfers is fundamentally altered: besides the classical direct/inverse cascade, shear gives rise to a non-canonical anisotropic transverse cascade that redistributes energy over wavevector orientations. This angular transfer replenishes perturbation modes capable of transient, or nonmodal growth, thereby providing a positive feedback loop between nonlinear and linear processes in  the flow.  We study specific properties and quantitative characteristics of the nonlinear inverse and shear-induced transverse cascades in 2D shear flow turbulence by combining direct numerical simulations and analysis in the Fourier plane. To this end, we introduce diagnostic quantities based on angular and radial integration of  nonlinear transfer functions  in the Fourier plane to quantify and compare the intensities of both types of cascade.  We  show that the shear-induced transverse cascade dominates over the inverse cascade across a broad range of wavenumbers,  while the inverse cascade is weakened by shear. Thus, the nonlinear transverse cascade emerges as the dominant nonlinear process in 2D shear turbulence. The quantitative analysis presented here can be naturally extended to turbulence in 3D shear flows. 
    \end{abstract}
    \maketitle

    \section{introduction}
    
    Energy transfer across scales is one of the  defining characteristics in isotropic and homogeneous hydrodynamic turbulence,  for which the Kolmogorov-Obukhov theory predicts a direct cascade of energy in three-dimensional (3D) flows and an inverse cascade in two-dimensional (2D) flows, characterized by well-known power-law spectra in the inertial range \cite{Kolmogorov1941a,Kolmogorov1941b}. More fundamental formulations for isotropic turbulence were later developed by Heisenberg \cite{Heisenberg1948}, Chandrasekhar \cite{Chandrasekhar1949} and Kraichnan \cite{Kraichnan1967}. 

The dynamics of 2D turbulence, whether freely decaying or forced, have been extensively investigated through numerical simulations (e.g.,\cite{Benzi1988self,Ossia2001large,Lowe2005evolution,Taira2016network}, see also reviews \cite{Lesieur2008, Boffetta_Ecke2012, Alexakis2018, Alexakis2023quasi} and references therein) and laboratory experiments (e.g., \cite{Shin_etal2023,Baker_etal2023,Zhu_etal2024,Ding_etal2026,Antar_etal2026}) over several decades, with particular emphasis on the formation, evolution and interactions of coherent structures (e.g., vortices and zonal flows), the inverse energy cascade, vortex merging and the associated spectral properties. These studies mostly rely on the assumption of isotropy and homogeneity of turbulence, which is rarely satisfied in natural flows that often exhibit anisotropy and inhomogeneity due to external factors.

    Many natural and engineering flow systems are characterized by strong large-scale velocity shear \cite{Pedlosky1987,Tritton1988}, which is one of the major sources of flow anisotropy and fundamentally alters the dynamics of perturbations \cite{Terry2000suppression}. In spectrally,  or modally stable shear flows, where no exponentially growing modes exist, perturbations can exhibit  nonmodal growth due to the shear-induced non-normality (non-self-adjointness) of the linearized Navier–Stokes operator \cite{Trefethen1993,ButlerFarrell1992,FarrellIoannou1996, Henningson2001,Umurhan2004hydrodynamic,Jimenez2013, Chagelishvili2016}; this nonmodal  growth is transient in nature.  However, the transient character of the linear growth is ``imperfect'' in the sense that it leads only to the finite-time rather than the long-term sustenance of perturbations.  Nonlinearity plays a crucial role in providing positive feedback to the nonmodal growth -- it redistributes energy among Fourier modes so as to replenish those modes that can undergo transient  growth,  thereby sustaining turbulence.
    
    We demonstrated  in \cite{HortonChagelishvili2010,mamatsashvili2014, mamatsashvili2016} that in addition to the canonical nonlinear radial (inverse/direct) cascade in Fourier space,  flow shear gives rise to a topologically distinct type of anisotropic cascade that redistributes mode energies over wavevector orientations -- a process we refer to as \textit{the nonlinear transverse cascade}.   The transverse cascade is indeed capable of regenerating transiently growing modes and thereby providing a positive nonlinear feedback. So, it plays a key role in the sustenance of perturbations (turbulence).

    In this paper, we further investigate and quantitatively characterize this shear-induced anisotropic nonlinear transfer processes through direct numerical simulations (DNS) and an analysis of the underlying dynamics in Fourier plane, using 2D shear turbulence as a model system in which this processes can be most clearly illustrated.  This study is also motivated by the great importance of 2D turbulence in a wide range of geophysical (e.g., \cite{Rhines1975, Farrell_Ioannou2003, Farrell_Ioannou2007, Srinivasan_Young2012, Bakas_Ioannou2013}) and astrophysical (e.g., \cite {Bracco_etal1999, Klahr_Bodenheimer2003, Umurhan2004hydrodynamic, Johnson_Gammie2005,  Mamatsashvili_Rice2009, Lyra_etal2009, Lesur_Papaloizou2010}) shear flows.  We demonstrate that in 2D shear turbulence, the nonlinear dynamics is mostly governed by a shear-induced non-canonical transverse cascade rather than by the canonical inverse cascade. To this end, we introduce key concepts based on angular and radial integration of the relevant spectral quantities in Fourier space to quantify the inverse and transverse cascades of energy and demonstrate their action: the ``tortuous route'' of the inverse cascade formation and the robust, well-organized anisotropy of the transverse cascade.  These diagnostics allow us to compare the relative strengths of the inverse and transverse cascades and examine how  shear modifies the inverse cascade.  
    
    The paper is organized as follows: The physical model of the considered shear flow, the main equations, their Fourier transforms and various diagnostic quantities characterizing nonlinear transfer processes  in Fourier space are presented in Sec. II.  Numerical setup, general nonlinear evolution, analysis of the energy spectra, inverse and transverse cascades  and comparison of their relative strength are presented in Sec. III. Conclusions are given in Sec.  IV.
    
    \section{Physical model}    
    
    We consider 2D incompressible perturbations of velocity $\boldsymbol{u}=(u_x,u_y)$ and pressure $p$ on top of a base flow $\Ub_0 = (0,-Sx)$, which is directed along the $y$-axis and has a constant shear $S$ of velocity along the $x$-axis,  assumed to be positive $S>0$. This flow has spatially uniform density $\rho_0$ and pressure $p_0$.  The evolution of velocity perturbations of arbitrary amplitude is governed by the nonlinear Navier–Stokes equations
   \begin{eqnarray}
    \left( \frac{\pr}{\pr t} - Sx\frac{\pr}{\pr y}\right) u_x & = & -\frac{1}{\rho_0}\frac{\pr p}{\pr x} - \frac{\pr u_x^2}{\pr x} - \frac{\pr (u_x u_y)}{\pr y} \label{eq:1}\\
     & + & \nu \Delta u_x, \nonumber\\
    \left( \frac{\pr}{\pr t} - Sx\frac{\pr}{\pr y}\right) u_y & = & -\frac{1}{\rho_0}\frac{\pr p}{\pr y} - \frac{\pr (u_y u_x)}{\pr x} - \frac{\pr u_y^2}{\pr y} \label{eq:2}\\
     & + & Su_x + \nu \Delta u_y, \nonumber\\
    \frac{\pr u_x}{\pr x}+\frac{\pr u_y}{\pr y} & = & 0, \label{eq:3}
    \end{eqnarray}
    where $\nu$ is the kinematic viscosity. To analyze the spectral dynamics of the flow and in particular the effect of shear on nonlinear transfers, following \cite{HortonChagelishvili2010,mamatsashvili2014, mamatsashvili2016},  we decompose the perturbations into spatial Fourier modes, 
    \begin{equation}\label{eq:Fourier}
    {\Psi}(\r,t)=\int \tilde{\Psi}(\kb,t) e^{i\kb\cdot\r}d^2\boldsymbol{k},
    \end{equation}
    where $\Psi(\r,t)=(u_x,u_y,p)$ and  $\tilde\Psi(\r,t)=(\tilde u_x,\tilde u_y,\tilde p)$ are the corresponding Fourier transforms.  Substituting decomposition \eqref{eq:Fourier} into Eqs. \eqref{eq:1}-\eqref{eq:3}, we obtain the following equations for  the spectral velocities 
    \begin{eqnarray}
        \left(\frac{\partial}{\partial t} +S k_y \frac{\partial}{\partial k_x}\right)\tilde{u}_x & = & -ik_x\frac{\tilde p}{\rho_0} +ik_x\tilde{N}_{xx}\label{eq:uxk}\\
        &+&ik_y\tilde{N}_{xy}-\nu k^2\tilde{u}_x\nonumber \\
        \left(\frac{\partial}{\partial t} +S k_y \frac{\partial}{\partial k_x}\right)\tilde{u}_y & = & S\tilde{u}_x - ik_y\frac{\tilde p}{\rho_0} +ik_x\tilde{N}_{yx}\label{eq:uyk}\\
        &+&ik_y\tilde{N}_{yy}-\nu k^2\tilde{u}_y\nonumber \\
        k_x \tilde{u}_x + k_y \tilde{u}_y & = & 0, \label{eq:incomp}
    \end{eqnarray}
    where $k^2=k_x^2+k_y^2$ and $\tilde{N}_{xx}$, $\tilde{N}_{xy}=\tilde{N}_{yx}$, $\tilde{N}_{yy}$ denote the nonlinear transfer terms, which are the Fourier transforms of the corresponding nonlinear terms in Eqs. \eqref{eq:1} and \eqref{eq:2} and are given by convolutions of the spectral velocities
    \begin{equation}
        \tilde{N}_{mn}(\kb,t) = -\int \tilde{u}_m(\kb^\prime,t) \tilde{u}_n(\kb - \kb^\prime, t) d^2\boldsymbol{k^\prime}, \label{eq:nt}
    \end{equation}
    where $(m,n)=(x,y)$. Eliminating pressure $\tilde{p}$ from Eqs. \eqref{eq:uxk} and \eqref{eq:uyk} using incompressibility condition \eqref{eq:incomp},
    \begin{equation}
        \frac{\tilde{p}}{\rho_0} = -2i\frac{S k_y}{k^2}\tilde{u}_x + \sum_{m,n=x,y} \frac{k_m k_n}{k^2} \tilde{N}_{mn},
    \end{equation}
    substituting back into Eqs. \eqref{eq:uxk} and \eqref{eq:uyk}, multiplying these equations on the complex conjugate $\tilde{u}_x^{\ast}$ and $\tilde{u}_y^{\ast}$, respectively, and summing them up with their conjugate equations, we obtain the equation for  the evolution of the spectral energy density  $\Et = \rho_0({\left|\ut_x\right|}^2 + {\left|\ut_y\right|}^2)/2$ \cite{HortonChagelishvili2010, mamatsashvili2016}, 
    \begin{equation}
    \left(\frac{\pr}{\pr t} + Sk_y\frac{\pr}{\pr k_x}\right) \Et= S\Ht +\rho_0\Nt  - 2\nu k^2\Et. \label{eq:Ek} 
    \end{equation}
     This equation contains dynamical terms of linear and nonlinear origin. The linear terms arising from shear $S$ are the energy advection term $Sk_y\partial \Et/\partial k_x$ on the left hand side (see also Eqs. \ref{eq:uxk} and \ref{eq:uyk}) and the first term on the right hand side, which represents the Reynolds stress spectrum $\Ht=\rho_0(\tilde{u}_x\tilde{u}_y^{\ast}+\tilde{u}_x^{\ast}\tilde{u}_y)/2 = -2k_xk_y\Et/k^2$ multiplied by $S$. The second term, $\Nt$, is the nonlinear transfer term, which is given via $\tilde{N}_{xx}$, $\tilde{N}_{xy}$ and $\tilde{N}_{yy}$ as,
    \begin{equation}
         \Nt(\kb,t) = \frac{1}{2}\left(i\sum_{m,n=x,y}  k_m\ut_n^{*}(\kb,t)\tilde{N}_{mn}(\kb,t) + \mathrm{c.c.}\right).\label{eq:NtE}
    \end{equation}
    The third term on the right hand side describes  viscous dissipation. Since the velocity components $\ut_x$ and $\ut_y$ are linked by the incompressibility condition \eqref{eq:incomp}, their corresponding spectral energies $\Et_x=\rho_0|\ut_x|^2/2$ and $\Et_y=\rho_0|\ut_y|^2/2$ can be expressed via the total spectral energy $\Et$ as $\Et_x=k_y^2\Et/k^2$ and $\Et_y=k_x^2\Et/k^2$. Therefore, the main analysis of the spectral dynamics of perturbations can be performed using Eq. \eqref{eq:Ek} for the spectral energy alone, which will be the central equation of this study.
    

The advection term in Eqs. \eqref{eq:uxk} and \eqref{eq:uyk}, and hence in  Eq. \eqref{eq:Ek}, arises from the advective derivative along the base flow,  $-Sx\partial /\partial y$, on the left hand side of the main Eqs. \eqref{eq:1} and \eqref{eq:2} and describes the drift of  modes with nonzero streamwise wavenumber $k_y\neq 0$ parallel to the $k_x$-axis due to shear in the Fourier $(k_x,k_y)$-plane. The modes with $k_y > 0$ and $k_y < 0$ travel, respectively, along and
opposite the $k_x$-axis at a speed $S|k_y|$. This drift term merely advects the energy of these modes,  leaving their total energy  unchanged,  because the integral of this term over the entire Fourier plane is zero, $\int k_y\partial \Et/\partial k_xd^2\boldsymbol{k}=0$.
    
he Reynolds stress spectrum multiplied by shear, $S\Ht$, is responsible for the energy exchange between the base flow and perturbation modes. The modes extract energy from the flow and undergo shear-induced nonmodal growth when this term is positive, $S\Ht>0$, and give energy back to the flow and decay when it is negative $S\Ht<0$. This term has a distinct anisotropic distribution in the $(k_x,k_y)$-plane: it is positive in the second and fourth quadrants ($k_x k_y<0$) and negative in the first and third quadrants ($k_x k_y>0$). This implies that only a mode with $k_x k_y<0$ can extract energy from the base flow and grow until it drifts into the region $k_x k_y>0$ where it starts to decay. Thus, the drift of modes along the $k_x$-axis first through the growth region, where energy is injected from the flow into these modes, and then through the decay region renders  their entire nonmodal amplification process transient.
    
The nonlinear term $\Nt$ describes the redistribution of the spectral energy in the Fourier plane via nonlinear triadic interactions among modes with wavevectors $(\kb, \kb', \kb-\kb')$, as represented  by the individual nonlinear transfer terms $\Nt_{xx}, \Nt_{xy}$ and $\Nt_{yy}$ (Eq. \ref{eq:nt}) for the spectral velocity components, which determine $\Nt$  (Eq. \ref{eq:NtE}). These nonlinear transfers, however, conserve the total perturbation (turbulence) energy, since their net effect over the entire Fourier $(k_x,k_y)$-plane vanishes, $\int  \Nt(\kb,t)d^2\boldsymbol{k}=0$. Consequently, only the total Reynolds stress in combination with shear $S$ can act as a source for the total perturbation energy if $\int S \Ht(\kb,t)d^2\boldsymbol{k}>0$,  extracting it  from the base flow through the nonmodal growth process. Although nonlinear transfers do not directly change the total energy, they play a key role in the long-term sustenance of perturbations in spectrally stable shear flows by  providing a positive feedback for the transient growth \cite{Gebhardt_Grossmann1994, Baggett_etal1995, Grossmann2000, Eckhardt_etal2007, mamatsashvili2016, sornette2026}. 

We demonstrated in \cite{HortonChagelishvili2010, mamatsashvili2014,mamatsashvili2016} that shear significantly alters the structure of nonlinear transfers in shear flows compared with the classical case without mean shear, giving rise to a topologically distinct type of anisotropic cascade in Fourier space -- the nonlinear transverse cascade -- which redistributes spectral energy over wavevector orientations.  Specifically,  each nonlinear triadic interaction proceeds in a complex (random) manner both radially along $\kb$ and transversely to it, that is, over the angle to $\kb$,  but collectively these interactions lead to a regular net transverse  cascade of energy  in shear flows, which proceeds mostly in the transverse but also in the radial directions in Fourier space. By contrast, in isotropic 2D turbulence without mean shear, the collective effect of nonlinear triadic interactions leads to a net inverse energy cascade in the radial direction in Fourier space, while no net transfer occurs in the transverse direction. Although individual triadic interactions can redistribute energy among different wavevector orientations, their transverse contributions cancel out statistically when averaged over many such interactions due to the  isotropic nature of turbulence, resulting in zero net transverse  transfer. Thus,  the shear-induced nonlinear transverse cascade  fundamentally differs from the classical radial (direct/inverse) cascade process.  It plays a central role in sustaining turbulence in shear flows by continually replenishing nonmodally growing modes, which in turn extract energy from the base flow and feed it into turbulence \cite{mamatsashvili2014, mamatsashvili2016, gogichaishvili2017,mamatsashvili2020}.

The main goal of the present paper is to extend our previous studies \cite{HortonChagelishvili2010,mamatsashvili2014,mamatsashvili2016}, where we focused primarily on the qualitative properties of the nonlinear transverse cascade and its interplay with linear nonmodal growth, by carrying out a detailed quantitative analysis of the effects of flow shear on nonlinear transfers, using a simple yet fundamental model of 2D flow with constant shear. As distinct from those studies, the present work places particular emphasis on a systematic comparison between the shear-induced transverse  cascade and classical radial cascade,  which corresponds  to the inverse energy cascade  in 2D turbulence considered here (see Sec.  III).  Specifically, we will quantify (i) the intensity of the nonlinear transverse cascade relative to that of the radial cascade at different wavenumbers and (ii) the influence of shear on the radial cascade. To this end, we introduce several diagnostics below to quantitatively characterize both types of cascade.

\subsection{Diagnostics of nonlinear transfers}
     
Flow shear shapes the structure of the nonlinear transverse cascade in Fourier space and governs how it redistributes energy across wavevectors. Indeed, as we show below (Fig. \ref{fig:E_H_N_spectra}), the nonlinear transfer function $\Nt$ exhibits a notable anisotropic structure in the $(k_x,k_y)$-plane similar to that of the Reynolds stress spectrum multiplied by shear, $S\Ht$: it is predominantly positive, $\Nt>0$, in the second and fourth quadrants ($k_xk_y<0$), where $S\Ht>0$, and predominantly negative, $\Nt<0$, in the first and third quadrants ($k_xk_y>0$), where $S\Ht<0$.

First we define time-window averaging over an interval $\Delta T$ centered at time $t$   to smooth out rapid temporal fluctuations in the spectral quantities while preserving their long-term structure and evolution:
    \begin{equation}
        \langle \tilde{f}(\kb,t)\rangle = \frac{1}{\Delta T} \intop_{t-\Delta T/2}^{t+\Delta T/2} \tilde{f}(\kb,t^\prime) dt^\prime, \label{eq:aver_t}
    \end{equation}
    where the window width $\Delta T$ is chosen such as to encompass several characteristic temporal oscillations of the total energy (Fig. \ref{fig2}) and typically has a value of $\Delta T=20$.  In particular, a time-window average of the total energy integrated in the $(k_x,k_y)$-plane is defined as $\langle E(t)\rangle= \int \langle \Et(\kb,t)\rangle d^2 \boldsymbol{k}$. 

To quantify and compare the intensities of the nonlinear transverse and radial cascades, we introduce the following integral quantities of $\Nt$ in polar coordinates $(k,\theta)$, where $k=|\kb|$ is the magnitude of the wavevcetor $\kb$ and $\theta$ denotes its polar angle in the $(k_x,k_y)$-plane. This allows us to characterize the shear-induced anisotropy of nonlinear energy transfers through their angular dependence on $\theta$, associated with the transverse cascade and the radial cascade associated with the $\theta$-integrated part of the transfers.  We first define the integral of the time-window-averaged  $\Nt$ over all $k$ for a given $\theta$,
\begin{equation}
I_{\theta}(\theta,t) = \int_0^\infty \langle \Nt(\kb,t)\rangle k dk, \label{eq:aver_k}
\end{equation}
which describes the angular, or transversal redistribution of the spectral energy. As shown below, this quantity clearly demonstrates the  modification of nonlinear transfers due to shear.
    
To define the intensity of the radial (along $\kb$) cascade, we  integrate $\langle \Nt\rangle$ over polar angle $\theta'$ and $k'$ to obtain energy flux,
    \begin{equation}
        F(k,t) = \frac{1}{\langle E(t)\rangle} \intop_{k}^{\infty} \intop_0^{2\pi} \langle \Nt(\kb^\prime,t) \rangle  k^\prime {dk}^\prime d\theta^\prime, \label{eq:F}
    \end{equation}
    where we have normalized the flux by the time-window-averaged total energy $\langle E(t)\rangle$ to facilitate comparisons across different cases. Equation \eqref{eq:F} represents the energy flux through  a circle of radius $k$ due to the nonlinear transfers. Its positive value $F>0$ corresponds to a direct cascade from lower $k^{\prime}<k$ to higher $k^{\prime}>k$  wavenumbers, while its negative value $F<0$ to an inverse cascade from higher to lower wavenumbers. 
    Together with  $F$, we  also define a related quantity
    \begin{equation}
        I_R(k,t) = \frac{1}{\langle E(t)\rangle} \intop_{k}^{\infty} \left|\intop_0^{2\pi} \langle\Nt(\kb^\prime,t) \rangle d\theta^{\prime}\right| k^\prime {dk}^\prime, \label{eq:I_R}
    \end{equation}
    which  quantifies the intensity of radial cascade regardless of its sign. It is obtained by integrating over $k'$ the absolute value of the shell, or angle-integrated $\langle \Nt\rangle$ that  determines the radial cascade.  Like $F$, $I_R$ is also normalized by the total perturbation energy to facilitate quantitative comparisons.
    
    To quantify the total intensity of nonlinear transfers, which are anisotropic due to shear and can result in sign changes of $\Nt$ in the Fourier plane [Fig. \ref{fig:E_H_N_spectra}(e)], we define the following quantity via similar integration over $\theta'$ and $k'$ as in Eq. \eqref{eq:I_R} but for the absolute value of $\langle \Nt \rangle$
    \begin{eqnarray}
        I(k,t) = \frac{1}{\langle E(t)\rangle} \intop_{k}^{\infty} \intop_0^{2\pi} |\langle \Nt(\kb^\prime,t) \rangle | k^\prime dk^\prime d\theta^{\prime}. \label{eq:I}
    \end{eqnarray}
    It measures the net intensity of nonlinear  transfers of energy in the range of wavenumbers $k'\geq k$ regardless of the transfer direction and in general involves contributions from both the radial and transverse cascades. To isolate the transverse component, we subtract from $I$ the radial cascade intensity $I_R$, 
    \begin{eqnarray}
        I_T(k,t) = \frac{I(k,t)-I_{R}(k,t)}{2}.\label{eq:I_T}
    \end{eqnarray}
   This quantity thus measures the intensity of the shear-induced net nonlinear transverse cascade, where the factor $1/2$ takes into account symmetry of $\Nt$ with respect to the inversion of $\kb$, i.e., $\Nt(-\kb,t)=\Nt(\kb, t)$.  In the absence of shear, $S=0$, the nonlinear transfers are statistically isotropic in the $(k_x,k_y)$-plane, so that $\Nt$ is independent of the polar angle $\theta$ on average.  Consequently, $I=I_R$ and hence $I_T=0$ by definition, indicating that the net nonlinear transverse transfers vanish, i.e., there is no transverse cascade, as it should be in isotropic turbulence without mean shear. Since both $I_T$ and $I_R$ are similar types of functions of wavenumber magnitude $k$, their values can be directly compared to assess the relative intensities of the radial and transverse cascades, as will be done in the following analysis.
     
     As noted above,  each nonlinear triadic interaction process in Fourier plane involves transfers of spectral energy both: (i) across wavevector orientations and (ii) along wavevector itself. The latter increases or decreases the length-scale of perturbations. However, the net inverse or direct cascade is produced generally not via decrease or increase of $k$, respectively, in every single nonlinear interaction process,  but through a ``tortuous route'' in the Fourier plane as a result of cumulative effect of many random triadic interactions.  In other words, the flow shear in addition to its key effect -- giving rise to the net nonlinear transverse cascade -- it also affects the ``tortuous route'' through which the radial cascade develops, modifying its flux $F$ and intensity $I_R$ compared to that in the absence of shear (see Sec. III).

 Finally, we note that the diagnostic quantities $I_{\theta}$, $F$, $I_R$ and $I_T$ provide a systematic framework for quantifying the relative importance of transverse and radial types of nonlinear energy cascades and facilitate a detailed analysis of nonlinear redistribution of energy in Fourier space.  Although in this work these quantities are defined for 2D shear turbulence using polar coordinates in the $(k_x,k_y)$-plane, they can be readily generalized to the 3D case by introducing spherical coordinates $(k,\theta,\phi)$ in the Fourier $(k_x,k_y,k_z)$-space and replacing the polar area element $k'dk'd\theta'$ with the spherical volume element $k'^2\sin\theta' dk'd\theta' d\phi'$ in the corresponding integrals. Integration over $k'$ then yields the angular dependence of the transfers, characterizing their anisotropy, whereas integration over shells of constant $k$, i.e., over $\theta'$ and $\phi'$, yields radial transfers depending on $k$.



\begin{table}
    \begin{centering}
    \begin{tabular}{|c|ccc||c|ccc|}
    \hline 
    label & $Re$ & $a$ & $S$ & label & $Re$ & $a$ & $S$\tabularnewline
    \hline 
    Re5a1s1 & $10^{5}$ & 0.1 & 1 & Re6a4s1 & $10^{6}$ & 0.8 & 1\tabularnewline
    Re5a2s1 & $10^{5}$ & 0.2 & 1 & Re7a1s1 & $10^{7}$ & 0.1 & 1\tabularnewline
    Re5a3s1 & $10^{5}$ & 0.4 & 1 & Re7a2s1 & $10^{7}$ & 0.2 & 1\tabularnewline
    Re5a4s1 & $10^{5}$ & 0.8 & 1 & Re7a3s1 & $10^{7}$ & 0.4 & 1\tabularnewline
    Re6a1s1 & $10^{6}$ & 0.1 & 1 & Re6a1s0 & $10^{6}$ & 0.1 & 0\tabularnewline
    Re6a2s1 & $10^{6}$ & 0.2 & 1 & Re6a2s0 & $10^{6}$ & 0.2 & 0\tabularnewline
    Re6a3s1 & $10^{6}$ & 0.4 & 1 & Re7a1s0 & $10^{7}$ & 0.1 & 0\tabularnewline
    \hline 
    \end{tabular}
    \par\end{centering}
    \caption{\label{tab:1} List of all the simulations done with ($S=1$) and without ($S=0$) shear with the corresponding values of $Re$ and the initial amplitude, $a$, of perturbations.}
    \end{table}

\subsection{Numerical setup}

    To analyze the flow dynamics, we solve Eqs. (\ref{eq:1})-(\ref{eq:3}) in a square domain $-L/2\leq x,y\leq L/2$ of side length $L$ in the $(x,y)$-plane using the pseudo-spectral code SNOOPY \cite{Lesur_Longaretti2007, Lesur2015}.  As is customary in simulations of constant shear flows without rigid boundaries, we adopt periodic boundary conditions in the streamwise $y$-direction and shear-periodic in the streamcross $x$-direction (e.g.,  \cite{Umurhan2004hydrodynamic, Lesur_Longaretti2005, mamatsashvili2014, mamatsashvili2016}).  Although here we consider a square domain for simplicity,  as we also  checked, a qualitatively similar dynamics also emerges in rectangular domains ($L_x \neq L_y$) in both physical and Fourier plane.

From now on, we non-dimensionalize lengths by $L$, so that the domain size becomes 1, time by a time unit $T$, velocity by $L/T$ and pressure and kinetic energy density by $\rho_0L^2/T^2$. The time unit is chosen as $T=S^{-1}$ for the cases with shear, so that the normalized shear parameter is equal to 1, and the same value of $T$ is retained for the time normalization in the cases without shear. The main parameter of the flow is the Reynolds number $Re = L^2/ T\nu$, which is varied, taking values $Re=10^5$, $10^6$ and $10^7$. The  numerical resolutions corresponding to these $Re$ increase accordingly and are $N_x\times N_y=128\times 128$, $512\times 512$ and $1024\times 1024$, respectively, to ensure that viscous scales are always resolved.  Since DNS are conducted in a finite domain, the Fourier $(k_x,k_y)$-plane is represented by a discrete Cartesian grid of wavenumbers. For the adopted square domain of length $L=1$, the wavenumber spacing is $\Delta k_x=\Delta k_y=2\pi/L=2\pi$ and the wavenumbers are given by $k_x=n_x\Delta k_x$ and $k_{y}=n_y\Delta k_y$, where $n_x=0, \pm 1, \pm 2, ...\pm N_x/2$ and $n_y=0, \pm 1, \pm 2, ...\pm N_y/2$ are the integers denoting mode numbers.

The DNS are started with random initial conditions. Specifically, at $t=0$, the spectral velocity perturbations, $\ut_x(\kb,0)$ and $\ut_y(\kb,0)$, are represented by random complex values in the range of wavevectors $2\pi/L\leq |\kb| \leq 31(2\pi/L)$ in the $(k_x,k_y)$-plane, whose amplitudes and phases at each wavevector are uniformly distributed in the ranges $[0,a]$, where $a$ is the maximum amplitude, and $[0,2\pi]$, respectively, and are set to zero at $\kb=0$ and larger wavenumbers $|\kb|>31(2\pi/L)$. After that the reality requirement, $\ut_x(-\kb,0)=\ut_x^{\ast}(\kb, 0)$, $\ut_y(-\kb,0)=\ut_y^{\ast}(\kb, 0)$, and incompressibility condition (\ref{eq:incomp}) are imposed on these velocity components.  By varying the initial amplitude, $a$, of velocity perturbations and $Re$, we investigate the dependence of the onset of nonlinear dynamics and the subsequent evolution of the flow on the magnitude of initial perturbations.  For comparison,  we also did simulations in the absence of shear, $S=0$, for the same initial conditions and $Re$.  Table \ref{tab:1} lists all the simulations done with the corresponding $a$ and $Re$.
     

    \begin{figure} \includegraphics[width=1.0\columnwidth]{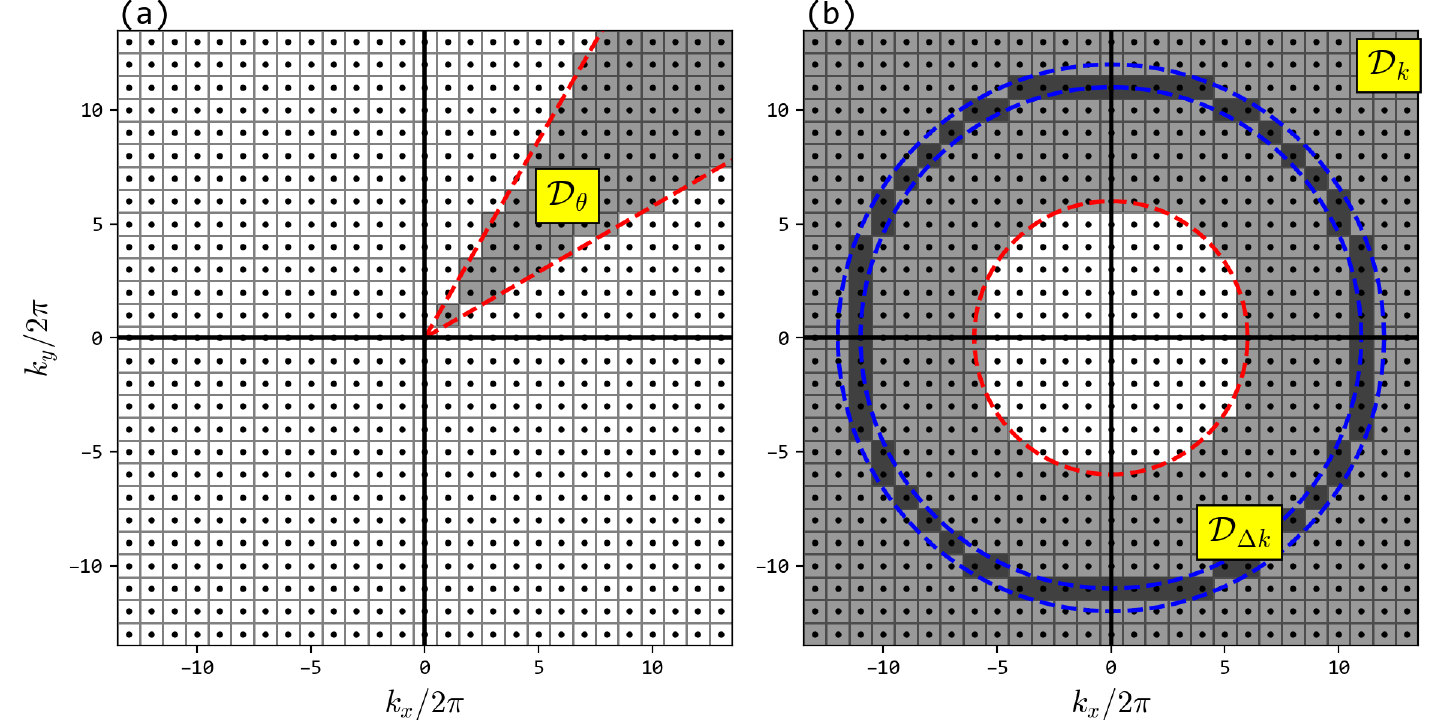}
    	\caption{Regions of discrete modes in the Fourier $(k_x,k_y)$-plane over which summations are done in the corresponding discrete forms of  the diagnostic quantities $I_{\theta}$, $F$, $I_R$ and $I$: (a) the angular sector $\mathcal{D}_{\theta}$ (grey) in Eq. \eqref{eq:aver_k_discr}, (b) the broad region $\mathcal{D}_{k}$ (grey) outside the circle of radius $k$ in Eqs. \eqref{eq:F_discr} and \eqref{eq:I_discr} and one of the shells $\mathcal{D}_{\Delta k}$ (blue) in Eq. \eqref{eq:I_R_discr}.}
    	\label{fig1}
    \end{figure}

 In the finite domain where wavenumbers are discrete,   the total kinetic energy $E$ is computed by summing the spectral energy $\Et$ over all discrete Fourier modes in the $(k_x,k_y)$-plane,
\begin{equation}
E(t)=\sum_{k_x,k_y} \Et(k_x,k_y,t)=\frac{1}{2}\int \boldsymbol{u}^2dxdy, 
\end{equation}
which, owing to the adopted normalization with the domain length $L=1$, is equal to the total  energy of perturbations over the domain  in the $(x,y)$-plane.   The various integrals in the polar coordinates $(k,\theta)$  involved in the main diagnostic quantities $I_{\theta}$, $F$, $I_R$ and $I$ defined above are similarly computed via summation over discrete Fourier modes lying within the corresponding regions of the $(k_x,k_y)$-plane (Fig. \ref{fig1}),  as described  below.

The integration over wavenumber magnitude $k$ in the angular transfer function $I_{\theta}(\theta,t)$ (Eq. \ref{eq:aver_k}) is replaced by summation  over discrete wavevectors $\kb'=(k_x',k_y')$ that are located inside an angular sector with an opening angle $\Delta\theta$ centered at a polar  angle $\theta$ [Fig. \ref{fig1}(a)]. The corresponding polar angles  of these wavevectors, $\theta'={\rm atan2}(k_y',k_x')$ satisfy $\theta-\Delta\theta/2 \leq \theta' \leq \theta+\Delta \theta/2$, where ${\rm atan2}$ is the two-argument ${\rm arctangent}$ function.  Denoting the set of Fourier modes within this angular sector by $
\mathcal{D}_{\theta}=\left\{(k_x',k_y'): \left|\theta'-\theta\right| \leq \Delta\theta/2 \right\}$,
the quantity $I_{\theta}$ can be written in terms of the sum over these modes and takes the form 
\begin{equation}
    I_{\theta}(\theta,t)=
    \sum_{\mathcal{D}_{\theta}}\langle\Nt(k_x',k_y',t)\rangle.
    \label{eq:aver_k_discr}
\end{equation}
We choose $\Delta \theta=0.2$, for which, as we checked, the sector $\mathcal{D}_{\theta}$ contains sufficiently large number of modes to yield statistically smooth dependence of the resulting $I_{\theta}$ on $\theta$.  However, larger but comparable values of the opening angle $\Delta\theta \gtrsim 0.2$ yield nearly similar profiles of $I_{\theta}$.

Similarly, the integration over $\theta'$ and $k'$ in $F$ (Eq. \ref{eq:F}) and $I$ (Eq. \ref{eq:I}) is replaced by summation over all discrete modes lying on or outside the circle of a given radius $k$ in the $(k_x,k_y)$-plane, whose wavevectors $\kb'$ satisfy $|\kb'|\geq k$ [Fig. \ref{fig1}(b)]. Denoting the set of such modes by $
\mathcal{D}_{k}=\{(k_x',k_y'): |\kb'|\geq k\}$,  the expressions for $F$ and $I$ can then be written as sums over the modes within the region $\mathcal{D}_{k}$, 
\begin{eqnarray}
    F(k,t) &=&
    \frac{1}{\langle E(t)\rangle}
    \sum_{\mathcal{D}_{k}}
    \langle\Nt(\kb',t)\rangle,
    \label{eq:F_discr}\\
    I(k,t) &=&
    \frac{1}{\langle E(t)\rangle}
    \sum_{\mathcal{D}_{k}}
    |\langle\Nt(\kb',t)\rangle|.
    \label{eq:I_discr}
\end{eqnarray}
To compute $I_R$ (Eq. \ref{eq:I_R}) for discrete Fourier modes, which involves angle integration at a given $k'$ and then integration of its absolute value over $k'$,  we define a shell of width $\Delta k=2\pi/L$  and a central radius $k$ [Fig. \ref{fig1}(b)],  following a standard technique used in turbulence theory \cite{Alexakis2007, Alexakis2018}.  The integration over $\theta'$ is replaced by summation over discrete wavevectors lying inside this shell, satisfying $k-\Delta k/2 \leq |\kb'| \leq k+\Delta k/2$. Denoting the set of these modes as $
\mathcal{D}_{\Delta k}=\left\{(k_x',k_y'): |k'-k| \leq \Delta k/2\right\},$
expression for $I_R$ can be written as a double sum first over a shell $\mathcal{D}_{\Delta k}$ with a given radius $k'$ and then over these $k'$ larger than $k$,
\begin{equation}
I_R(k,t) =
    \frac{1}{\langle E(t)\rangle}
    \sum_{k'\geq k} \lvert\sum_{\mathcal{D}_{\Delta k}}  \langle\Nt(\kb',t)\rangle\rvert.\label{eq:I_R_discr}
\end{equation}
Finally, $I_T$, quantifying the intensity of the transverse cascade, is given for the discrete modes as before by the same Eq. \eqref{eq:I_T},  but with the discrete forms of $I$ and $I_R$ given by Eq. \eqref{eq:I_discr} and Eq. \eqref{eq:I_R_discr}, respectively.  These quantities, which characterize shear-induced anisotropic nonlinear cascade processes in shear flows,  will be analyzed below  for 2D shear turbulence. The wavevector magnitude $k$ is itself sampled at discrete values, $k=n\Delta k$, where $\Delta k=2\pi$ for the adopted square  domain and $n=1,2,..N_x/2$ is a positive integer.

We emphasize that interpolation of the spectral data from the discrete Cartesian Fourier grid $(k_x,k_y)$ onto a polar grid $(k,\theta)$ is not required in Eqs.  (\ref{eq:aver_k_discr})-(\ref{eq:I_R_discr}) for computing the diagnostic quantities $I_{\theta}$, $F$, $I$ and $I_R$.  As discussed above, these quantities are evaluated directly by summing over the discrete Fourier modes lying within the corresponding radial shells or angular segments in the $(k_x,k_y)$-plane. This approach avoids additional interpolation errors, which could be particularly significant at low wavenumbers, where the Fourier modes are sparsely distributed and the spectral anisotropy is most pronounced.  It also preserves the original values of the nonlinear transfer term $\Nt$ obtained from the DNS data without introducing  numerical approximations associated with interpolation.

    \begin{figure}
		\includegraphics[width=1.0\columnwidth]{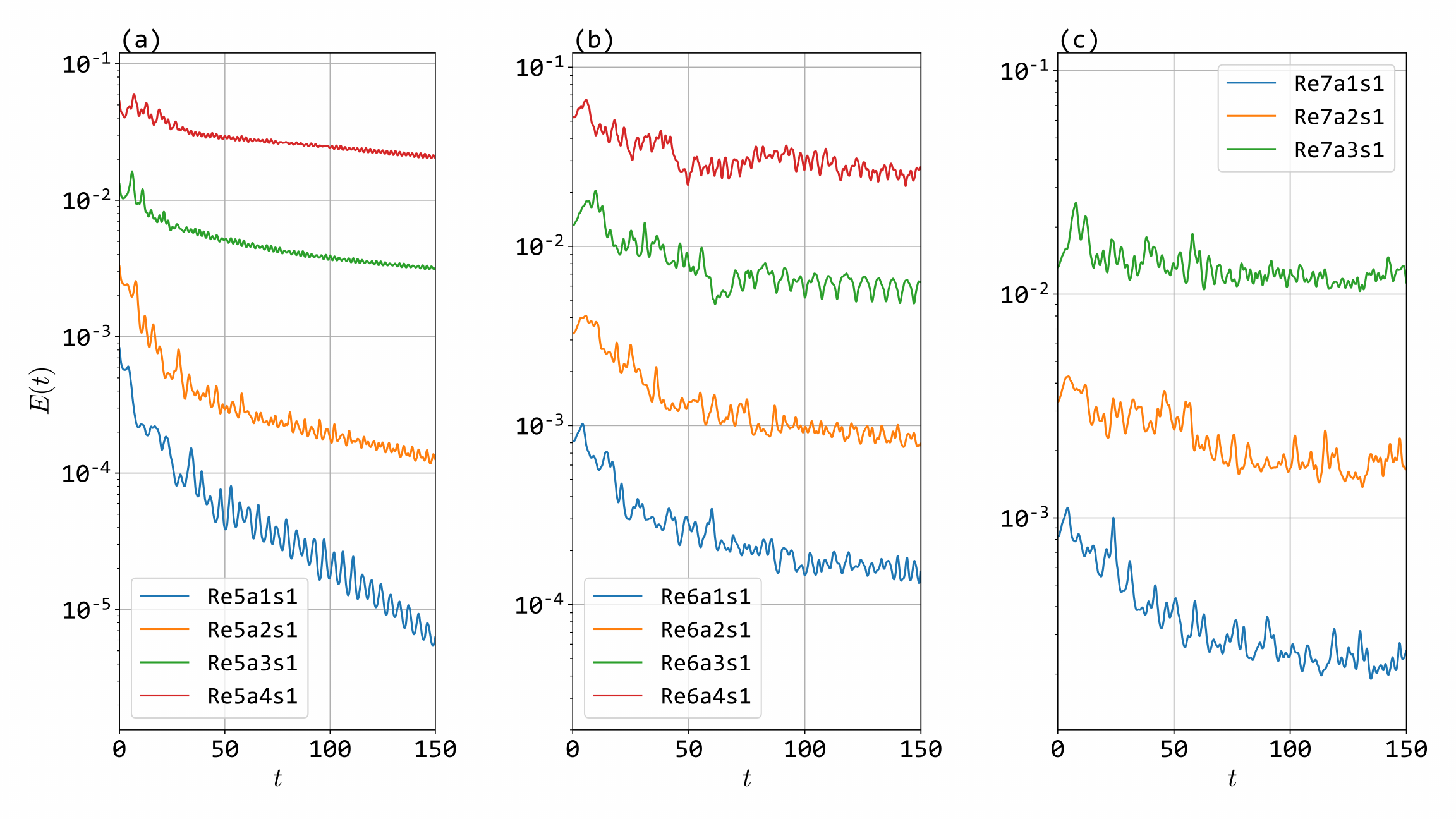}
		\caption{Evolution of the total energy of perturbations, $E$, for different Reynolds numbers (a) $Re=10^5$, (b) $Re=10^6$ and (c) $Re=10^7$ and initial amplitudes $a$ corresponding to the simulations listed in Table I.}  \label{fig2}
	\end{figure}
    
    \begin{figure}
		\includegraphics[width=1.0\columnwidth]{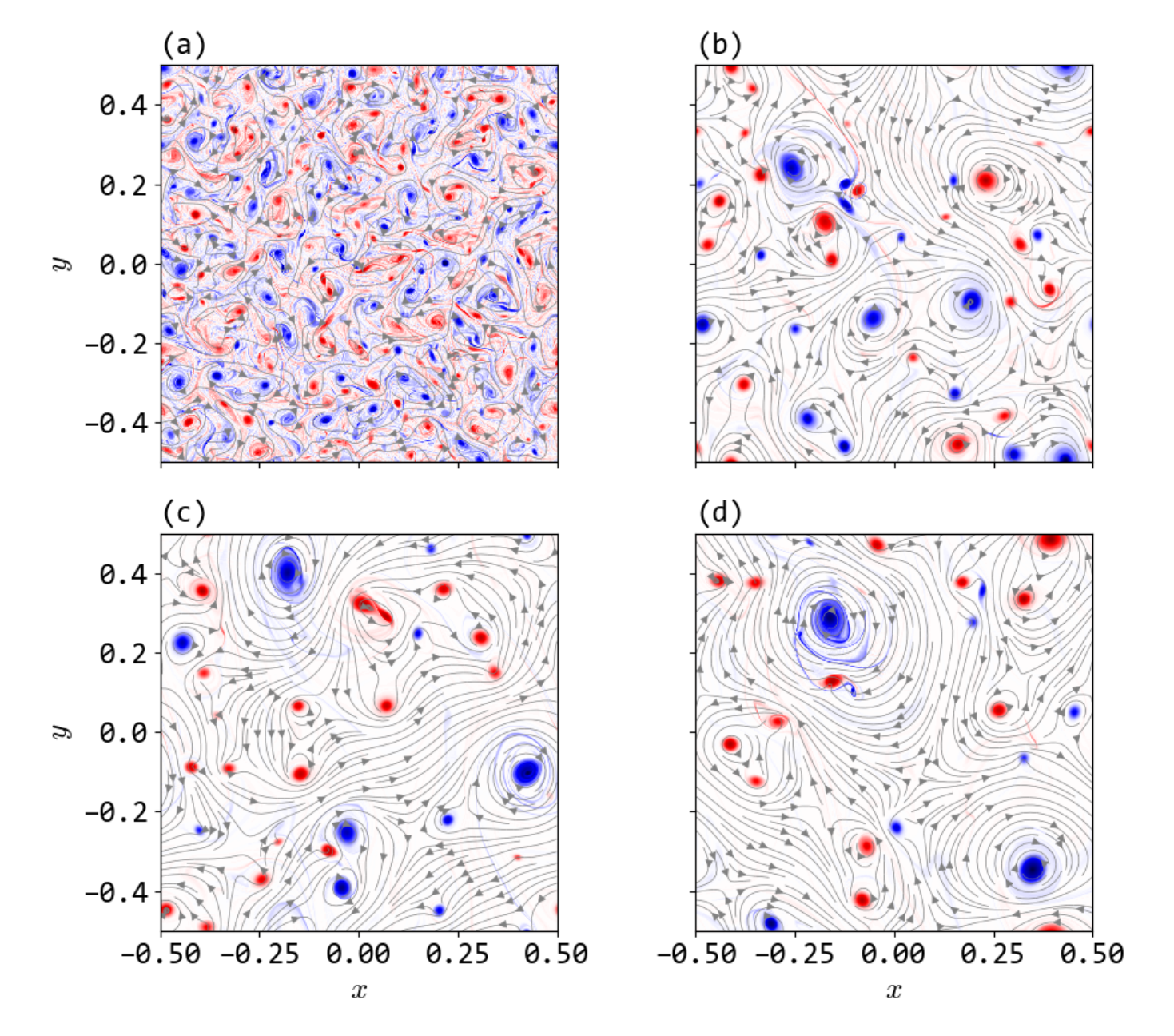}
		\caption{Map of vorticity $\omega_z$ with overplotted velocity streamlines in the $(x,y)$-plane for the run ${\rm Re6a3s1}$ at different stages of evolution.  During the initial adjustment stage at (a) $t = 2$, it is dominated by many small-scale vortices, while later at (b) $t = 20$, (c) $t=30$ and (d) $t=40$, during  the asymptotic decay stage of the established  2D turbulence, vortices merge and grow in size, decreasing in number.} \label{fig3}
	\end{figure}
    
 \section{Simulation results}    

    Figure \ref{fig2} shows the evolution of the total energy, $E$, of perturbations for different $Re$ and initial amplitude $a$.  For lower $Re\lesssim 10^4$ (not shown), the flow remains laminar at all considered $a$, with perturbations being sheared away and dissipated due to viscosity. At $Re\gtrsim 10^5$, a transition from a laminar to a longer-lived nonlinear regime of 2D turbulence is observed for sufficiently large $a$.  However, despite the presence of shear, 2D turbulence eventually decays at large times, since at finite $Re$, as it follows from Eq. \eqref{eq:Ek}, the total enstrophy of perturbations monotonically decreases with time due to viscous dissipation,
    \begin{equation}
    \frac{d}{dt}\sum_{k_x,k_y} k^2\Et d^2\kb=-\frac{2}{Re}\sum_{k_x,k_y} k^4\Et d^2\kb < 0.  \label{eq:enstrophy}
    \end{equation}
    In the inviscid limit,  Eq. \eqref{eq:enstrophy} describes the conservation of enstrophy in 2D flows \cite{Lesieur2008}, which  thus also remains valid for the velocity perturbation in the considered flow with constant shear and uniform vorticity.  It is seen from Fig. \ref{fig2} that increasing the initial amplitude $a$ at fixed  $Re$ or increasing $Re$ at a fixed $a$ results in longer lifetimes of turbulence and slower decays,  suggesting that nonlinear transfers play an important role in maintaining 2D turbulence  against dissipation. In other words, the higher the initial perturbation amplitude and the lower viscosity, the longer the turbulence persists before eventually decaying.

    This turbulent state is characterized by multiple vortical structures of different length-scales, as seen in Fig. \ref{fig3} that depicts  $z$-component of vorticity perturbation $\omega_z=\partial u_y/\partial x-\partial u_x/\partial y$ in the $(x,y)$-plane at different times. The vortices gradually merge and grow in size due to the inverse cascade, as is typical of 2D turbulence \cite{Lesieur2008, Umurhan2004hydrodynamic, Johnson_Gammie2005, Alexakis2023quasi}. Note that both co-rotating vortices with vorticity $\omega_z<0$ aligned with the base shear flow vorticity $\omega_{0z}=-S$ and counter-rotating vortices with oppositely directed vorticity $\omega_z>0$ persist throughout the evolution. This is consistent with the approximate conservation of vorticity in 2D flows at high but finite $Re$, given that the initial random vorticity field contains both positive and negative values with nearly equal weights. In what follows, we instead focus on the spectral dynamics of turbulence in Fourier plane to better elucidate the effect of shear on the nonlinear processes.

    \begin{figure}
		\includegraphics[width=1.0\columnwidth]{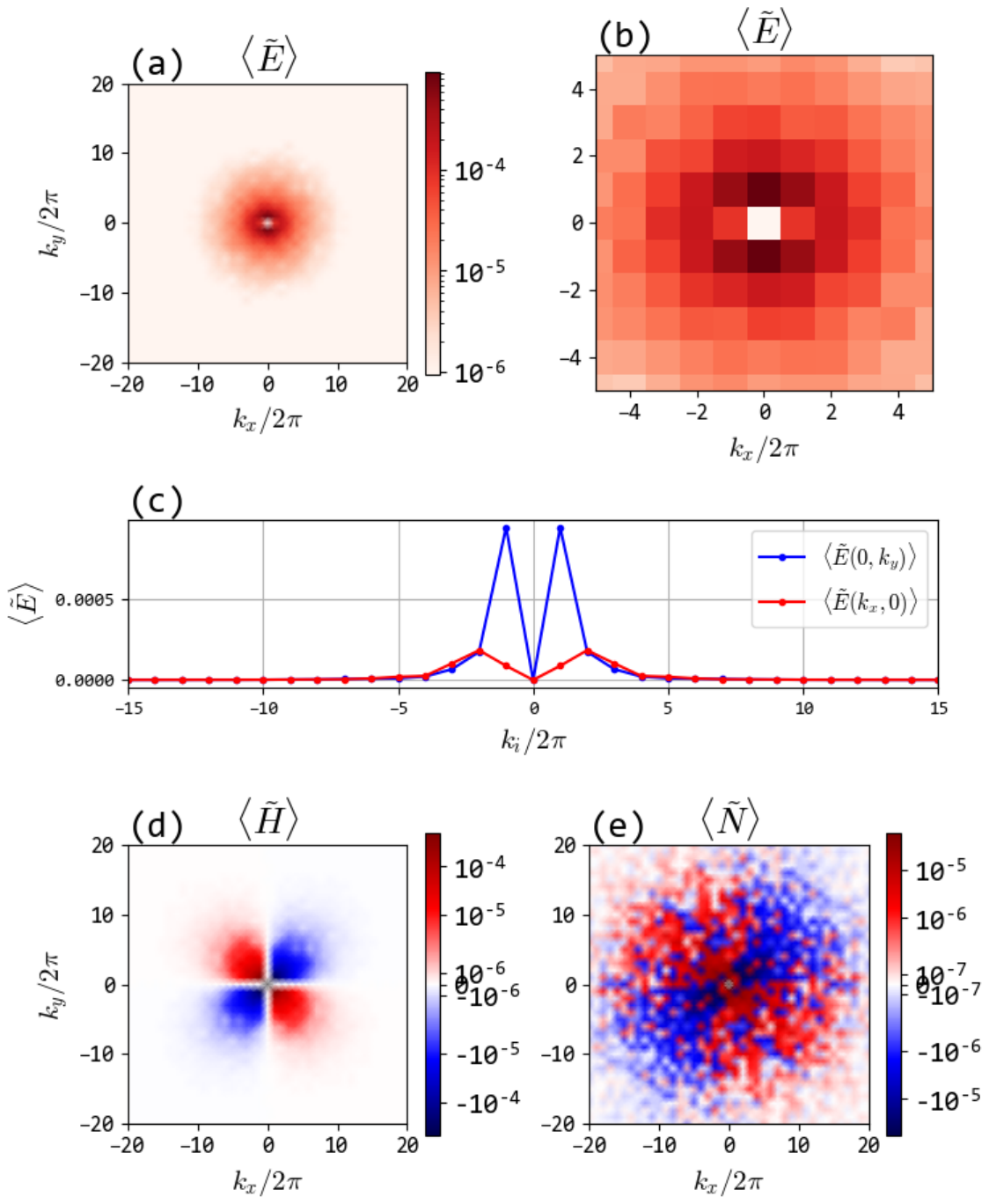}
		\caption{Spectra of (a) energy $\Et$ with its (b) zoomed-in structure at lower wavenumbers and (c) $k_x$- and $k_y$-sections, respectively, at $k_y=0$ and $k_x=0$, as well as (d) the Reynolds stress spectrum $\Ht$ and (e) the nonlinear transfer term $\Nt$ in the $(k_x,k_y)$-plane in the turbulent state for the run Re6a3s1.  All these spectra are time-window-averaged around  $t=40$ with the window width $\Delta T=20$, as defined by Eq.  \eqref{eq:aver_t}.  Note that $\Ht$ and $\Nt$ exhibit similar shear-induced anisotropic structure,  which jointly determine the energy spectrum. The Reynolds stress mediates the nonmodal growth of modes where it is positive $\Ht>0$ (given that $S=1$), whereas $\Nt$ describes the  transverse cascade  -- from the regions where $\Nt<0$ (blue) to the regions where $\Nt>0$ (red).  These red regions,  where both $\Ht>0$ and $\Nt>0$,  overlap, indicating positive nonlinear  feedback due to the transverse cascade --  it replenishes those modes that can undergo nonmodal growth.} \label{fig:E_H_N_spectra}
	\end{figure}

	\subsection{Spectral dynamics of 2D shear turbulence}
	
    Figure \ref{fig:E_H_N_spectra} shows the time-window-averaged spectra of the energy, $\Et$, Reynolds stress, $\Ht$, and the nonlinear transfer term $\Nt$ in the $(k_x,k_y)$-plane in the turbulent state.  All these spectra exhibit distinct spectral anisotropy induced by shear. $\Et$ reaches higher values around $k_x=0$, along the $k_y$-axis, and decreases with increasing  $|k_x|$ and $|k_y|$ [Figs. \ref{fig:E_H_N_spectra}(a) and  \ref{fig:E_H_N_spectra}(b)]. The degree of anisotropy is most pronounced at lower wavenumbers and decreases at higher wavenumbers.  This is also evident from the $k_x$- and $k_y$-sections of the energy spectrum at $k_y=0$ and $k_x=0$, respectively,  in Fig. \ref{fig:E_H_N_spectra}(c), which differ most strongly at low wavenumbers but nearly overlap at moderate and high wavenumbers.
    
    The anisotropy of $\Ht$ is different from that of the energy spectrum [Fig. \ref{fig:E_H_N_spectra}(d)], which, as discussed above, is mainly associated with the sign changes of the factor $-k_xk_y$ in its expression.  This term in combination with shear $S$ is positive, $S\Ht>0$, in the second and fourth quadrants ($k_xk_y<0$), indicating that modes with these wavenumbers extract energy from the base flow and undergo nonmodal amplification as they drift along the $k_x$-axis through these quadrants.  As a result, the mode energy can reach its maximum near $k_x=0$, consistent with the peak of the energy spectrum in this region. After crossing the $k_x=0$ point, the modes enter the first and third quadrants ($k_xk_y>0$), where this term becomes negative, $S\Ht<0$, and therefore their energy starts to decrease. It is seen in Fig. \ref{fig:E_H_N_spectra}(d) that these regions with positive and negative values of $S\Ht$ in the $(k_x,k_y)$-plane have similar form and absolute values, so that the sum of $S\Ht$ over all wavenumbers, $\sum_{k_x,k_y}S\Ht$, i.e., the net energy injection from the base flow into turbulence,  is on average nearly zero in time. This implies that 2D shear turbulence should eventually decay at sufficiently long times, consistent with the enstrophy evolution (Eq. \ref{eq:enstrophy}).

    The nonlinear transfer term $\Nt$ also exhibits an overall anisotropic structure  [Fig. \ref{fig:E_H_N_spectra}(e)],  describing  energy redistribution over wavevector orientation from the regions where $\Nt<0$  to the regions where $\Nt>0$  in the $(k_x,k_y)$-plane. This redistribution is mediated by  nonlinear interactions among modes and is the essence of the transverse cascade \cite{HortonChagelishvili2010,mamatsashvili2014}.  The anisotropy of the nonlinear term is similar to that of the Reynolds stress spectrum,  since both are shaped by shear. 

This alignment between the linear and nonlinear processes is a key feature of perturbation dynamics in shear flows. It reflects the tendency of nonlinear transfers (transverse cascade) to redistribute energy  in a manner to provide a positive feedback to  the shear-induced nonmodal growth -- they continually replenish modes mostly in the region $k_xk_y<0$ where  $S\Ht>0$,  so that these modes,  undergoing nonmodal amplification,  ensure energy injection into turbulence from the base flow.  This cooperative interplay between linear nonmodal growth and the nonlinear transverse cascade underlies the self-sustenance of perturbations (turbulence) in shear flows and shapes the associated anisotropic energy spectrum \cite{HortonChagelishvili2010, mamatsashvili2014, mamatsashvili2016, gogichaishvili2017,mamatsashvili2020}.   However, in the present 2D flow case,  as noted above,  these modes eventually return energy to the base  flow  and decay when they drift into the region  $k_xk_y>0$ where $S\Ht$ becomes negative.
    
    \begin{figure}
		\includegraphics[width=1.0\columnwidth]{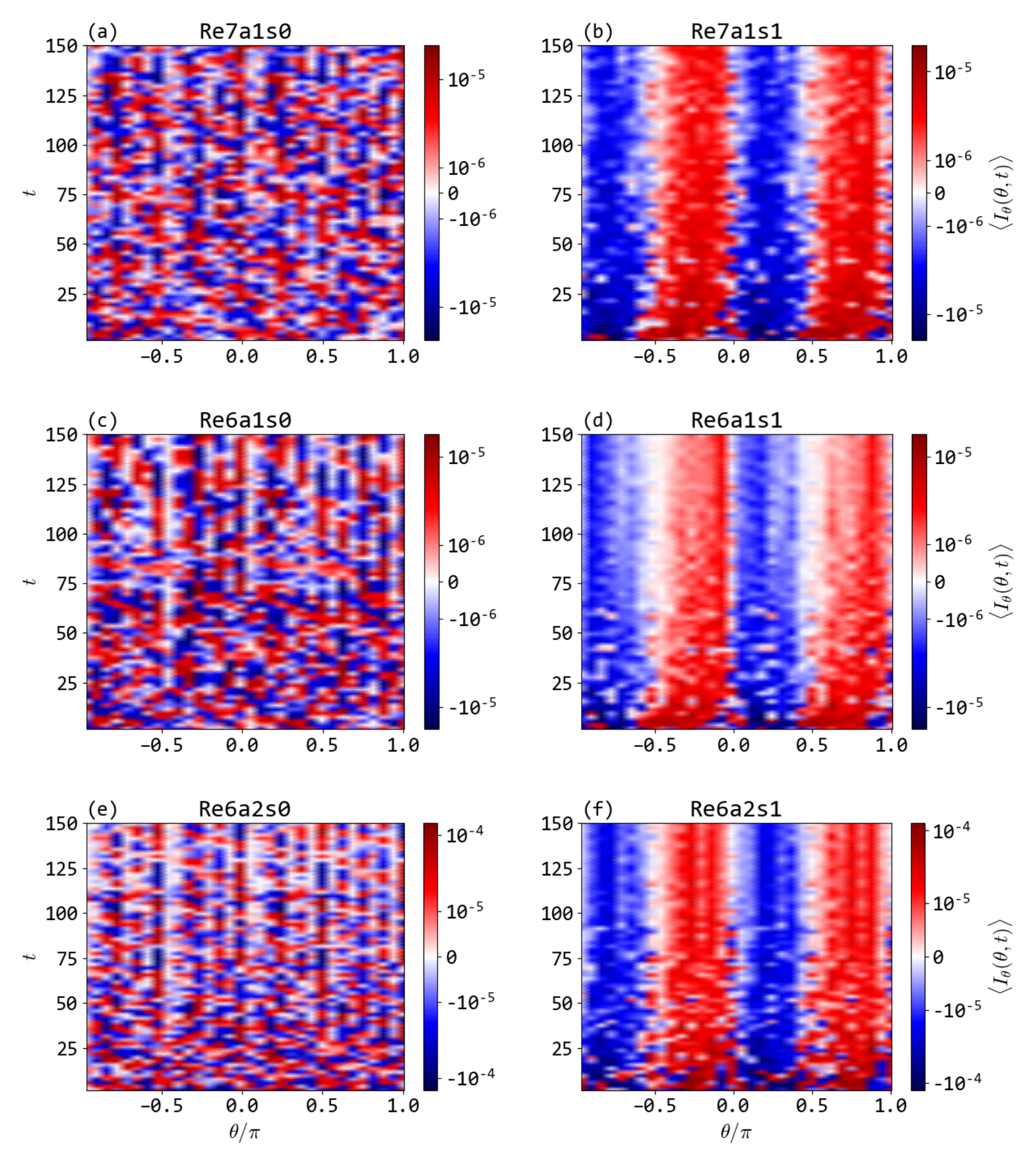}
		\caption{The nonlinear angular transfer $I_{\theta}(\theta,t)$ as a function of  $\theta$ and time $t$ for different Reynolds numbers (a,b) $Re=10^7$ and (c-f) $Re=10^6$ and initial amplitudes (a-d) $a=0.1$ and (e,f) $a=0.2$. The left panels (a,c,e) correspond to the cases without shear, $S=0$, while the right panels (b,d,f) to the cases with shear, $S=1$. The panels are labeled according to the runs in Table \ref{tab:1}. Note the pronounced angular rearrangement and organization of the nonlinear transfers due to shear in all the cases in contrast to those without shear, which reflects the net transverse cascade of energy from the blue to the red regions.} \label{fig:angular_transfers}
	\end{figure}

    Figure \ref{fig:angular_transfers} shows the nonlinear angular transfer function $I_{\theta}(\theta,t)$ with respect to $\theta$ and time $t$ in the turbulent state for different $a$ and $Re$,  in the  cases with, $S=1$, and without, $S=0$, shear.  It clearly demonstrates the strong effect of shear on the nonlinear transfer process, substantially rearranging and organizing  its angular structure compared with that in the shearless case.  In the absence of shear, $I_{\theta}$ exhibits irregular angular variations but remains statistically uniform, or isotropic with respect to $\theta$ [Figs. \ref{fig:angular_transfers}(a), \ref{fig:angular_transfers}(c) and \ref{fig:angular_transfers}(e)], indicating no systematic net angular, or transverse redistribution in the Fourier plane. In fact, this irregularity is a manifestation of the ``tortuous route'' of nonlinear inverse cascade, where the net transverse cascade cancels out. By contrast, a pronounced angular organization  of $I_{\theta}$ occurs due to shear [Figs. \ref{fig:angular_transfers}(b), \ref{fig:angular_transfers}(d) and \ref{fig:angular_transfers}(f)]: it becomes systematically positive at $\pi/2 \leq \theta \leq \pi$ and $-\pi/2 \leq \theta \leq 0$ corresponding to the second and fourth quadrants of the $(k_x,k_y)$-plane, respectively, and negative at $0 \leq  \theta \leq \pi/2$ and $-\pi \leq \theta \leq -\pi/2$, corresponding to the first and third quadrants, respectively.  This organized angular dependence  of  $I_{\theta}$, consistent with the anisotropic structure of $\Nt$ in the $(k_x,k_y)$-plane [Fig. \ref{fig:E_H_N_spectra}(d)],  describes the transverse cascade of energy from the blue to the red angular sectors  and persists during the evolution,  starting from the early stage, for all considered $a$ and $Re$.

\begin{figure}
		\includegraphics[width=1.0\columnwidth]{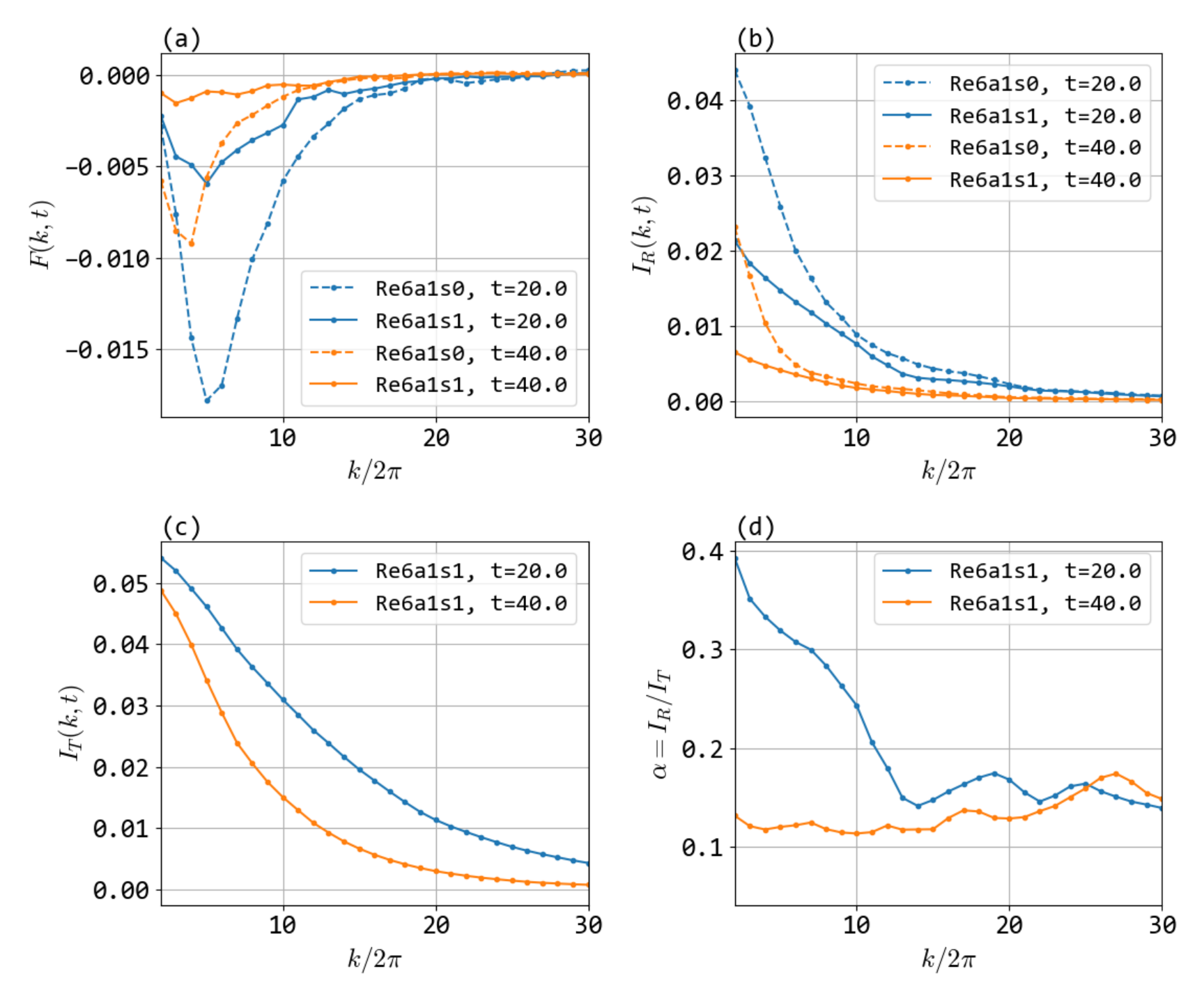}
		\caption{Diagnostic quantities characterizing the inverse cascade: (a) flux $F$ and (b) intensity $I_R$, and the transverse cascade: (c) intensity $I_T$, as functions of wavenumber $k$ at two different moments $t=20$ (blue) and $t=40$ (orange) for the run Re6a1s1.  For comparison, $F$ and $I_R$ for the run Re6a1s0  without shear with the same $Re$ and $a$ are also shown in panels (a) and (b) with dashed lines.  (d) The ratio of inverse to transverse cascade intensities, $\alpha=I_R/I_T$, as a function of wavenumber $k$, demonstrating the dominance of the transverse cascade over the inverse cascade.} \label{fig:radial_transverse}
	\end{figure}

    \subsubsection*{Transverse versus radial cascades}
    
  Apart from  the transverse cascade, shear-induced anisotropic nonlinear transfers also comprise  radial cascade characterized by the energy flux $F$ and the intensity $I_R$.  Having examined the angular structure of the transfers,  we now analyze how the radial cascade is modified by shear and compare its intensity with that of the transverse cascade characterized by $I_T$.
    
    Figures \ref{fig:radial_transverse}(a) and \ref{fig:radial_transverse}(b) show $F$ and  $I_R$, respectively, at two different time moments in cases with and without shear. As mentioned above, both quantities have been normalized by the respective total energy of perturbations in each case in order to make quantitative comparison between the shear and shearless regimes meaningful. In both cases, $F$ remains negative, $F<0$, over the entire range of wavenumbers, implying the radial cascade proceeds from higher to lower $k$, consistent with inverse cascade of energy typical of 2D turbulence. It is evident that shear significantly weakens the inverse cascade:  the magnitudes of $F$ and $I_R$ in the absence of shear are much larger than those in the presence of shear.  This reduction of the inverse cascade in shear flows can be attributed to the tendency of shear to increase the magnitude of the streamcross wavenumber $k_x$ of modes through their drift during successive nonlinear triadic interactions. This, in turn, counteracts the inverse cascade of energy toward lower wavenumbers along the ``tortuous route'' of its development discussed above, thereby leading to an overall statistical reduction in the inverse cascade  intensity.  Note also that, in both the shear and shearless cases, the absolute values of $F$ and $I_R$,  and hence the strength of the inverse cascade, decrease with time.
    
    Figure \ref{fig:radial_transverse}(c) shows the transverse cascade intensity $I_T$ at different times. Its  overall shape as a function of $k$ remains nearly unchanged with time, but decreases in magnitude as the turbulence slowly weakens. To compare it with the intensity of the inverse cascade, we plot the ratio $\alpha=I_R/I_T$ versus $k$ in Fig. \ref{fig:radial_transverse}(d). It is seen that $\alpha \leq 0.4$ at all wavenumbers, indicating that the transverse cascade is stronger than the inverse  cascade.  $\alpha$ decreases with time especially at low $k$ due to decrease in the inverse cascade intensity with time. In other words, the shear-induced anisotropic transverse cascade appears to be the dominant nonlinear process underlying the dynamics of 2D shear turbulence.

    \section{Conclusions}
    
    In this paper, we investigated the non-canonical nature of linear and nonlinear dynamical processes in shear flows using the model of 2D turbulence in a simple yet fundamental configuration of incompressible plane flow with constant shear. For this purpose, we combined DNS and analysis of perturbation dynamics in the Fourier $(k_x,k_y)$-plane. The main focus was on the quantitative characterization of the topologically distinct type of anisotropic nonlinear cascade processes induced by flow shear -- the non-canonical transverse cascade, which was first revealed in our previous studies \cite{HortonChagelishvili2010, mamatsashvili2014, mamatsashvili2016}, and its comparison with the classical inverse cascade typical of 2D turbulence.  By first performing an analysis in the physical $(x,y)$-plane, we showed that at sufficiently high Reynolds numbers and initial amplitude of perturbations, the flow transitions to a longer-lived 2D turbulence regime characterized by vortical structures of different sizes, merging into larger vortices as a result of the inverse cascade of energy. However, despite energy injection from the base flow, this 2D shear turbulence gradually decays due to viscous dissipation.  We found that turbulence persists longer with increasing initial perturbation amplitude and/or Reynolds number.
    
    In contrast to this classical picture of 2D turbulence in physical plane, completely different dynamics unfolds in the Fourier plane due to flow shear.  Shear renders both linear and nonlinear processes strongly anisotropic, both exhibiting similar types of  orientation and pattern of anisotropy in the $(k_x,k_y)$-plane. This anisotropy of the nonlinear processes gives rise to the net transverse cascade of energy over wavevector orientations  together with the classical inverse energy cascade that operates  radially along the wavevector in the Fourier plane typical of 2D turbulence.  Using suitably defined integral diagnostic quantities  to characterize the intensities of the inverse and transverse nonlinear cascades, we showed that (i) the inverse cascade persists in all cases but is significantly weakened by shear and (ii) the shear-induced transverse cascade dominates over the inverse cascade across a broad range of wavenumbers. Thus, the transverse cascade appears to be the dominant nonlinear process in the considered  shear flow, redistributing energy anisotropically over wavevector orientations in the Fourier plane.
    
   Overall, our analysis showed that the velocity shear of the flow does not merely amplify or damp perturbations but fundamentally restructures nonlinear processes and consequently dynamical properties and balances. The dynamics of perturbations (turbulence) is governed by the interplay of shear-induced linear nonmodal and anisotropic nonlinear transfer processes, with the nonlinear transverse cascade playing a key role in this dynamics.  In particular, the combined effect of nonmodal growth and the transverse cascade leads to the formation of a distinctive spectral anisotropy in shear flow turbulence, which is not captured by the classical Kolmogorov theory of homogeneous isotropic turbulence without mean shear.  Although an experimental investigation of shear flow turbulence is beyond the scope of this paper, our findings can provide a basis not only for further theoretical investigations but also for experimental studies aimed at understanding nonlinear cascade and transport processes in shear flow turbulence.

    \section{Acknowledgments}
    This work was supported by the Shota Rustaveli National Science Foundation of Georgia (SRNSFG) (Grant No. GHZ-24-048) and by the Deutsche Forschungsgemeinschaft (DFG) with Grant No. MA10950/1-1. We thank the  referees for useful comments that improved the presentation of our work.

\bibliography{references}

\end{document}